\documentclass[journal=ancac3,manuscript=article]{achemso}
\usepackage[version=3]{mhchem} 

\usepackage{graphicx}
\usepackage{dcolumn}
\usepackage{bm}
\usepackage{braket}
\usepackage{xcolor}
\usepackage{tablefootnote}
\usepackage{array}
\usepackage{setspace}
\usepackage{float}
\usepackage{multirow}
\newcolumntype{C}[1]{>{\centering\arraybackslash}p{#1}}

\newcommand{\red}{\color{red}}
\def\red#1 {\textcolor{red} {#1} }

\title{Efficient Generalized Kohn-Sham Density Functional Theory within an Orthogonalized Projector Augmented Wave Framework}
\author{Dimitri Bazile}
\email{baziledimitri@gmail.com}
\affiliation{Department of Chemistry and Biochemistry, University of California, Los Angeles, Los Angeles, CA 90095, USA}
\author{Barry Y. Li }
\affiliation{Department of Chemical and Biological Physics, Weizmann Institute of Science,
Rehovot 7610001, Israel}
\author{Yuji Kon}
\affiliation{Department of Chemistry and Biochemistry, University of California, Los Angeles, Los Angeles, CA 90095, USA}
\author{Tucker Allen}
\affiliation{Department of Chemistry and Biochemistry, University of California, Los Angeles, Los Angeles, CA 90095, USA}
\author{Minh Nguyen}
\affiliation{Center for Computing Research, Sandia National Laboratories, Albuquerque, NM 87123, USA}
\author{Daniel Neuhauser}
\email{dxn@ucla.edu}
\affiliation{Department of Chemistry and Biochemistry, University of California, Los Angeles, Los Angeles, CA 90095, USA}
\begin{document}


\begin{abstract}
We combine the orthogonalized projector augmented-wave (OPAW) method with an efficient approach to generalized Kohn-Sham density functional theory (GKS-DFT) that enables hybrid-functional calculations on coarse real-space grids. High-momentum components of the exchange kernel are sampled using a sparse-stochastic basis, while the low-momentum components are treated deterministically. In addition, the GKS-DFT states are projected onto a subspace of local or semilocal DFT states near the Fermi level. Molecular benchmarks on hydrocarbon and flavylium polymethine dye systems demonstrate close agreement with norm-conserving pseudopotential (NCPP) and all-electron atom-centered localized-orbital (AO) basis-set implementations. By enabling coarser grids and reducing the cost of exact exchange through a hybrid deterministic-stochastic representation of the Coulomb operator, OPAW GKS-DFT leads to a reduction of the computational cost by a factor of five relative to NCPP-based calculations on finer grids.
\end{abstract}

\section{Introduction}

Hybrid exchange-correlation functionals improve the accuracy of density functional theory (DFT) by combining a portion of exact exchange with a local or semilocal exchange-correlation potential \cite{Becke1993,Heyd2003}. Inclusion of exact exchange reduces the self-interaction error present in the Kohn-Sham potential, correcting the common underestimation of band gaps and ionization potentials \cite{Dirac1930, Perdew1981, Perdew2009}. Hybrid functionals come in several forms, each describing the exchange interaction differently. The choice of functional depends on the system and the properties of interest.

Global hybrids, such as PBE0 and B3LYP, use a fixed fraction of exact exchange and are suitable for molecular structures and energetics \cite{Adamo1999,Henderson2008}. Range-separated hybrids (RSHs) partition the Coulomb interaction into short- and long-range components, with the crossover defined by a range-separation parameter, $\gamma$. Short-range screened hybrids, such as HSE06, are well suited for solids, metals, and defective materials \cite{Heyd2003,Peralta2006,Matindi2026}. Range separated hybrids, such as CAM-B3LYP, improve the description of long-range charge-transfer excitations \cite{Dreuw2004,Tawada2004}. Long-range-corrected, RSH (LRC-RSH) functionals, such as the Baer--Neuhauser--Livshits (BNL) \cite{Baer2005,Livshits2007,Baer2010} and $\omega$B97X\cite{ngyn2005, Chai2008} functionals, mitigate delocalization and self-interaction errors and improve the description of long-range charge-transfer and Rydberg excitations \cite{Kastinen2016,Kronik2012}. BNL determines $\gamma$ through a physical constraint specific to each system. BNL has been shown to yield more accurate ionization potentials, electron affinities, and fundamental gaps than local/semilocal functionals, often in close agreement with more expensive $GW$ methods. \cite{RefaelyAbramson2011, Allen2024}.

Despite the advantages of long-range hybrid functionals, the cost of evaluating exact exchange limits their application in large systems with hundreds to thousands of electrons. This is because exchange is a nonlocal operator, and its direct construction requires interactions between pairs of occupied orbitals, resulting in \(O(N^4)\) scaling with the basis-set size, \(N\). Two popular approaches used with atom-centered basis sets to reduce the cost of evaluating the exact exchange are density fitting, often referred to as the resolution-of-the-identity (RI) approach \cite{Ihrig2015,Ren2012}, and tensor hypercontraction (THC) \cite{Lee2019,Rettig2023,Hohenstein2012}. The density fitting approximates the four-index electron-repulsion integrals (ERIs) using two- and three-index tensors, allowing for a more efficient evaluation of the Fock exchange matrix \cite{Sherrill2010,Dunlap2000}. THC further factorizes the orbital-pair dependence into products of lower-rank matrices, reducing the computational and memory costs of exact exchange \cite{Hohenstein2012}.

Another approach uses occupied-projected stochastic orbitals to evaluate the Fock operator \cite{Neuhauser2015}. Random vectors are projected onto the occupied subspace, allowing $N_{\mathrm{stoc}}$ stochastic orbitals to replace the full set of $N_{\mathrm{occ}}$ occupied orbitals, with costs that scale gently with system size. However, this approach introduces sizable statistical errors.

To reduce the statistical error of fully stochastic hybrid DFT, we recently developed the near-gap hybrid DFT (ngH-DFT) approach for molecular and periodic systems \cite{Bradbury2023,Allen2025}. Rather than relying on stochastic orbitals to reduce the computational cost, ngH-DFT samples the exchange kernel itself by partitioning the reciprocal lattice vectors into deterministic and stochastic subspaces. Specifically, the long-range, low-momentum (low-$k$) components of the exchange are treated deterministically, while the short-range, high-momentum (high-$k$) components are represented using a sparse stochastic basis. This partitioning reduces the statistical error relative to the projected stochastic-orbital approach by treating the dominant contributions to the exchange operator deterministically.

To further reduce the computational cost, the Hamiltonian is represented in a subspace of \(M=N_v+N_c\) ``active'' local-density-approximation (LDA) DFT orbitals near the Fermi level, where \(N_v\) and \(N_c\) denote the numbers of active valence and conduction orbitals, respectively. Occupied states below the active subspace are referred to as valence-core states and are accounted for through a perturbative correction to the exchange operator. The resulting computational cost scales as $O\left[M^2\left(N_{\mathrm{cov}}+N\log N+N_{\mathrm{scf}}N_vN_{\xi_{\alpha}}\right)\right]$. Here, \(N_{\mathrm{scf}}\) is the number of SCF cycles, \(N_{\mathrm{cov}}\) is the average number of times each wave vector \(k\) is sampled, \(N_{\xi_{\alpha}}\) is the number of stochastic vectors used to sample the high-\(k\) region, and \(N\) is the number of real-space grid points.

The approach employs norm-conserving pseudopotentials (NCPPs), which replace the strong Coulomb potential of the nucleus and the effects of core electrons with smooth effective potentials acting on the valence electrons\cite{Hamann1979,Troullier1991}. However, NCPPs can require fine real-space grids, or equivalently, large plane-wave kinetic-energy cutoffs, to accurately represent the rapid oscillations of the electronic wavefunction near the nucleus.

In this work, we combined the orthogonalized projector augmented-wave (OPAW) method with ngH-DFT. The projector augmented-wave (PAW) method, developed by Bl\"ochl, Kresse, and Joubert \cite{Blchl1994,Kresse1999}, makes plane-wave calculations more efficient by using smooth pseudo-wavefunctions while restoring accurate all-electron behavior near each nucleus through atom-centered corrections. PAW enables the calculation of properties such as core spectra and NMR shifts \cite{Charpentier2011,Ljungberg2011,Unzog2022} and has been combined with hybrid functionals in codes such as the Vienna Ab initio Simulation Package (VASP) and ABINIT \cite{Hutchinson2012,Gonze2016}.

Despite these advantages, the nonorthogonality of PAW wavefunctions complicates their use in stochastic methods. Previous approaches have addressed this issue by transforming the PAW states, enabling applications to stochastic DFT and occupied-projected stochastic hybrid DFT \cite{Zhang2020,Sharma2023}. Here, we instead use OPAW, which transforms the PAW generalized eigenvalue problem into an orthogonal representation. OPAW has previously been applied to real-time TDDFT \cite{Nguyen2024} and, more recently, to stochastic $GW$ \cite{Bazile2026}.

The manuscript is organized as follows. In the theoretical section, we describe the ngH-DFT approach within the OPAW formalism and refer to the combined approach as OPAW-ngH. We then compare the convergence of the ngH parameters and the computational costs of NCPP-ngH and OPAW-ngH using anthracene and fullerene (\(\mathrm{C}_{60}\)). Next, we benchmark both approaches against ORCA \cite{Neese2011} and NWChem \cite{Apr2020}. calculations using the CAM-LDA0, PBE0, and BNL functionals for hydrocarbon and flavylium polymethine dye systems. Finally, we discuss future applications of OPAW-ngh for calculating excited-state properties.

\section{Methodology}
\subsection{Hybrid DFT in the PAW and OPAW Formalisms}
Within PAW, the all-electron (AE) wavefunctions, $\psi^\mathrm{AE}_n$, are constructed from the smooth pseudo-wavefunctions, $\widetilde{\psi}_n$, through the linear transformation operator, $\hat{T}$:
\begin{equation}
    |\psi^\mathrm{AE}_n \rangle
    = \hat{T} |\widetilde{\psi}_n \rangle
    \equiv |\widetilde{\psi}_n \rangle
    + \sum_{a,i}
    \left(
    |\phi_i^{(a)} \rangle
    - |\widetilde{\phi}_i^{(a)} \rangle
    \right)
    \langle p_i^{(a)} | \widetilde{\psi}_n \rangle .
\label{eq:paw}
\end{equation}
Here, $a$ is the atomic index, and $i$ labels the partial-wave channels. The functions $\phi_i^{(a)}$ and $\widetilde{\phi}_i^{(a)}$ represent the all-electron atomic partial waves and their smoothed counterparts, respectively. The projector functions $p_i^{(a)}$ are dual to the smooth partial waves $\widetilde{\phi}_i^{(a)}$, satisfying $\langle p_i^{(a)} | \widetilde{\phi}_j^{(a)} \rangle = \delta_{ij}$ within the augmentation spheres.

Applying the PAW transformation to the generalized Kohn-Sham (GKS) equations yields:
\begin{equation}
    \widetilde{H} |\widetilde{\psi}_n \rangle = \epsilon_n \hat{S} |\widetilde{\psi}_n \rangle,
\label{eq:paw_eq}
\end{equation}
where $\widetilde{H}$ is the PAW GKS Hamiltonian and $\hat{S}$ is the overlap operator,
\begin{equation}
    \hat{S} = \hat{T}^\dagger \hat{T}.
\label{eq:overlap}
\end{equation}
The overlap operator ensures the orthonormality of the pseudo wavefunctions:
\begin{equation}
    \langle \psi_n | \psi_m \rangle
    = \langle \widetilde{\psi}_n | \hat{S} | \widetilde{\psi}_m \rangle
    = \delta_{nm}.
\label{eq:S_op}
\end{equation}

Within the PAW formalism, the GKS Hamiltonian ($\widetilde{H}$) is

\begin{equation}
    \widetilde{H} =\hat{T}_{KE}+v^{\gamma}(\widetilde{n}(r)+\hat{n}(r))+\widetilde{X}^{\gamma}+\hat{D}^{\gamma}.
\end{equation}
Here, $\hat{T}_{KE}=-\frac{1}{2}\nabla^2$ is the kinetic-energy operator and $v^{\gamma}(\widetilde{n}(r)+\hat{n}(r))$ is the local KS potential, which includes the Hartree, exchange-correlation and ionic potentials:
\begin{equation}
    v^{\gamma}(r)
    =v_H\!\left[\widetilde{n}(r)+\hat{n}(r)\right]
    +v_{\mathrm{xc}}^{\gamma}\!\left[\widetilde{n}(r)\right]
    +v_{\mathrm{loc}}(r).
\end{equation}
\begin{equation}
    \hat D^{\gamma} =
    \hat{D}^{\gamma}
    \left(\left\{\hat{n}_{ii}(r)\right\}_{i\in\mathrm{occ}}\right).
\end{equation}
The operator $\widetilde{X}^{\gamma}$ represents the exact nonlocal PAW exchange and  $ D^{\gamma}$ is a nonlocal operator arising from the transformation $\hat{T}$ that provides the all-electron corrections to $v^{\gamma}(\widetilde{n}(r)+\hat{n}(r))$ and $\widetilde{X}^{\gamma}$. Further details on $ \hat D^{\gamma}$ are provided in Refs. \cite{Zhang2020,Jollet2009}.

To construct $v^{\gamma}(\widetilde{n}(r)+\hat{n}(r))$ and  $\hat D^{\gamma}$, we require the smooth PAW valence density, $\widetilde{n}(r)$,  and the orbital-resolved compensation charge densities,  $\hat{n}_{ii}(r)$. The smooth PAW valence density and the total  compensation charge density are given by
\begin{equation}
    \widetilde{n}(r) =
    2\sum_{i\in\mathrm{occ}}|\widetilde{\psi}_i(r)|^2,
\end{equation}
and
\begin{equation}
    \hat{n}(r) =
    2\sum_{i\in\mathrm{occ}}\hat{n}_{ii}(r).
\end{equation}
Here, both sums run over the occupied spatial orbitals, and 
the factor of two accounts for spin degeneracy. The quantities 
$\hat{n}_{ii}(r)$ are the diagonal elements of the pair-density 
compensation charge, defined as
\begin{equation}
    \hat{n}_{ij}(r) =
    \sum_{a,IJ,LM}
    \langle \widetilde{\psi}_i | \widetilde{p}_I^a \rangle
    \langle \widetilde{p}_J^a | \widetilde{\psi}_j \rangle
    \hat{Q}_{IJ}^{LM,a}(r-R_a),
\end{equation}
where $a$ labels the atomic sites, $I$ and $J$ label the PAW projector channels, and $L$ and $M$ are the multipole indices. The function $\hat{Q}_{IJ}^{LM,a}$ is the atom-centered multipole compensation charge associated with the pair of PAW partial waves $I$ and $J$. Further details are provided in Ref. \cite{Torrent2010}.

Applying the screened exchange operator $\widetilde{X}^{\gamma}$
to an arbitrary GKS PAW state $|\widetilde{\psi}_i\rangle$ yields
\begin{equation}
\begin{aligned}
\langle r |
\widetilde{X}^{\gamma} | \widetilde{\psi}_i \rangle
&= \sum_j
X^{\gamma}[\widetilde{n}_{ij}(r)+\hat{n}_{ji}(r)]
\,\widetilde{\psi}_j(r) \\
&= \sum_j \widetilde{\psi}_j(r)
\int dr'\,
u_{\gamma}(|r-r'|)
\left[
\widetilde{n}_{ij}(r')
+\hat{n}_{ji}(r')
\right].
\end{aligned}
\end{equation}

The real-space long-range exchange kernel, $ u_{\gamma}(|r-r'|)$, in real space is defined as
\begin{equation}
    u_{\gamma}(|r-r'|)
    =
    \frac{\operatorname{erf}
    \left(\gamma|r-r'|\right)}
    {|r-r'|}.
\end{equation}
The Coulomb interaction is decomposed into short-range (SR) and long-range (LR) contributions using the Ewald splitting,
\begin{equation}
    \frac{1}{|r-r'|}
    =
    \frac{\operatorname{erfc}
    \left(\gamma|r-r'|\right)}
    {|r-r'|}
    +
    \frac{\operatorname{erf}
    \left(\gamma|r-r'|\right)}
    {|r-r'|}.
\end{equation}
where $\gamma > 0$ is the range-separation parameter with units of inverse length and $u^{\gamma}$ is the long-range Coulomb interaction. The range-separated exchange kernel is then given by
\begin{equation}
    v_{\mathrm{x}}^{\gamma}(|r-r'|)
    =
    \frac{\alpha}{|r-r'|}
    + \beta u^{\gamma}(|r-r'|)
    =
    \frac{\alpha+\beta\operatorname{erf}
    \left(\gamma|r-r'|\right)}
    {|r-r'|}.
\end{equation}
where $\alpha$ and $\alpha+\beta$ determine the short-range and asymptotic long-range fractions of exact exchange, respectively.

To obtain an orthonormal representation of the PAW GKS Hamiltonian and eigenstates, we apply the transformations

\begin{equation}
    \overline{H} = \hat{S}^{-1/2} \widetilde{H} \hat{S}^{-1/2},
\label{eq:opaw_ham}
\end{equation}
\begin{equation}
    |\overline{\psi}_n \rangle = \hat{S}^{1/2} |\widetilde{\psi}_n \rangle.
\label{opaw_state}
\end{equation}
Here, $\overline{H}$ and $|\overline{\psi}_n\rangle$ denote the OPAW GKS Hamiltonian and wavefunctions, respectively. This transformation yields the standard Hermitian eigenvalue problem:
\begin{equation}
    \overline{H}|\overline{\psi}_n \rangle = \epsilon_n |\overline{\psi}_n \rangle .
\label{eq:opaw_eq}
\end{equation}
The procedure for computing arbitrary powers of $\hat{S}$ is straightforward and efficient, and is described in detail in our previous work \cite{Li2020}.

Within the OPAW framework, instead of expressing the exchange matrix element as $S^{-1/2} \widetilde{X}^{\gamma} S^{-1/2}$, we  use: 

\begin{equation}
    X^{\gamma}_{n,m}=\langle \overline{\psi}_n | X^{\gamma} | \overline{\psi}_m \rangle.
\end{equation}
This follows from:
\begin{equation}
    \langle \psi_n^{\mathrm{AE}} | X^{\gamma} |\psi_m^{\mathrm{AE}} \rangle =-\sum_i \int f_i \widetilde{\psi}_n(r)\hat{T}^{\dagger}\hat{T}\widetilde{\psi}_i(r) dr\int u^{\gamma}(|r-r'|)\overline{\psi}_i(r')\hat{T}^{\dagger}\hat{T}\psi_m^{\mathrm{AE}}\, dr',
\end{equation}
using the relations

\begin{equation}
  T^{\dagger}T =   S = S^{1/2}S^{1/2}
\end{equation}
and
\begin{equation}
    S^{1/2}\widetilde{\psi}_n(r) = \overline{\psi}_n(r),
\end{equation}
leading to
\begin{equation}
    \langle \psi_n^{\mathrm{AE}} | X^{\gamma} | \psi_m^{\mathrm{AE}} \rangle=-\sum_i \int f_i\overline{\psi}_n(r)\overline{\psi}_i(r)dr \int u^{\gamma}(|r-r'|)\overline{\psi}_i(r')\overline{\psi}_m(r')\, dr'=\langle \overline{\psi}_n | X^{\gamma} | \overline{\psi}_m \rangle.
\end{equation}
Thus, the OPAW Hamiltonian becomes
\begin{equation}
\begin{aligned}
    \overline{H}
    &= S^{-1/2}
    \left[
        \hat{T}_{KE} + v^{\gamma}(r)
        + \widetilde{X}^{\gamma}
        +  \hat D^{\gamma}
    \right] S^{-1/2} \\
    &\approx S^{-1/2}
    \left[
        \hat{T}_{KE} + v^{\gamma}(r)
        + \hat{D}^{\gamma}
    \right] S^{-1/2}
    + X^{\gamma}.
\end{aligned}
\end{equation}

\subsection{OPAW-ngH}
In OPAW-ngH, the Hamiltonian is written as

\begin{equation}
    \overline{H} =
    S^{-1/2}\left[\hat{T}+v^{\gamma}(r)+ \hat D^{\gamma}\right]S^{-1/2}
    + X^{\gamma}_{\mathrm{core}}
    + X^{\gamma}_{\mathrm{val}}.
\end{equation}
the exchange operator  is separated into valence and valence core contributions,
\begin{equation}
    X^{\gamma} = X^{\gamma}_{\mathrm{val}} + X^{\gamma}_{\mathrm{core}}.
\label{eq:X}
\end{equation}

A subspace containing $M=N_{v}+ N_c$ states around the band gap is considered, where $N_v$ is the number of states below the HOMO and $N_c$ is the states above the LUMO.

The OPAW GKS orbitals are obtained by rotating the corresponding OPAW Kohn-Sham states, $\{\overline{\phi}_p\}$, using the OPAW rotation matrix $\overline C$:

\begin{equation}
    \overline{\psi}_s(r) = \sum_{p=1}^{M} \overline{\phi}_p(r) \overline{C}_{ps},
\end{equation}
where the indices $s$, $p$, and $q$ run over the $M$ ngH states.
$\overline{C}$ is used to construct the density 
matrix ($\overline{P}$) at each iteration:
\begin{equation}
    P_{qp} = \sum_{s=1}^{M} f_s \overline{C}_{qs} \overline{C}_{ps}^{*},
\end{equation}
where $f_s$ is the occupation number of the $s$-th ngH state:

\begin{equation}
f_s(\epsilon_s, \mu)= \frac{1}{1+\exp{\frac{\epsilon_s-\mu}{k_B T}}}
\end{equation}
The valence core states, i.e., the occupied states below the Fermi level that are not included in the in the near-gap subspace , are left unchanged.
\begin{equation}
    \overline{\psi}_f(r)=\overline{\phi}_f(r),\qquad f \in \mathrm{core}.
\end{equation}

The Hamiltonian matrix is evaluated in the basis of LDA Kohn-Sham states as

\begin{equation}
h_{pq}=\left\langle\overline{\phi}_p\middle|\overline{H}\middle|\overline{\phi}_q\right\rangle.
\end{equation}
The PAW electron and compensation charge densities are decomposed into core and valence contributions:

\begin{equation}
    n(r)=[\widetilde{n}(r) ]+ [\hat{n}(r)]=[\widetilde{n}^{\mathrm{val}}(r)+ \widetilde{n}^{\mathrm{core}}(r) ]+[\hat{n}^{\mathrm{val}}(r)+\hat{n}^\mathrm{core}(r)].
\end{equation}
where

\begin{equation}
    \widetilde n^\mathrm{val}(r)=2\sum_{i=1}f_i|\widetilde{\psi}_i(r)|^2=2 \sum_{pq} \overline \phi_q(r) \overline P_{pq} \overline \phi_q(r)
\end{equation}

\begin{equation}
    \widetilde n^\mathrm{core}(r)=2\sum_{f \in \mathrm{core}} |\widetilde{\phi}_f(r)|^2
\end{equation}

\begin{equation}
    \hat n^\mathrm{val}(r)=2\sum_{i} f_i \hat n_{ii}(r)
\end{equation}

\begin{equation}
    \hat n^\mathrm{core}(r)=2\sum_{i=1}^{N_\mathrm{core}}\hat n^\mathrm{core}_{ii}(r).
\end{equation}
$\hat{n}^{\mathrm{core}}_{ii}(r)$ and $\hat{n}_{ii}(r)$ are constructed from the core LDA PAW states $\{\widetilde{\phi}_i\}$ 
and the ngH PAW states $\{\widetilde{\psi}_i\}$, respectively. These states are obtained from the corresponding OPAW LDA valence core and ngH states from the following transformation:
\begin{equation}
    \widetilde{\phi}_i(r) = S^{-1/2} \overline{\phi}_i(r), \qquad
    \widetilde{\psi}_i(r) = S^{-1/2} \overline{\psi}_i(r),
\end{equation}
$X^{\gamma}_\mathrm{val}$ is expressed as a 4-index integral: 

\begin{equation}
    \begin{aligned}
    \langle \overline{\phi}_q | X^\gamma | \overline{\phi}_p \rangle&=-\sum_i f_i\bigl(\overline{\phi}_q\overline{\psi}_i\,|u^\gamma|\overline{\psi}_i \overline{\phi}_p)=-\sum_{st}\bigl(\overline{\phi}_q\overline{\phi}_s\,|u^\gamma|\overline{\phi}_t \overline{\phi}_p) \overline P_{st}.
\end{aligned}
\end{equation}

\subsection{Deterministic/Fragmented-Stochastic Decomposition of Coulomb Kernel}

The exchange kernel, $u^\gamma$, in reciprocal space is expressed as the following: 

\begin{equation}
    u^\gamma = \sum_k |k\rangle u^\gamma(k) \langle k|.
\label{eq:exhange_kernel}
\end{equation}
To evaluate the action of $u^{\gamma}$ efficiently, we first divide the full $k$-space into two regions separated by a cutoff $k_{\mathrm{cut}}$: a low-$k$ region ($k < k_{\mathrm{cut}}$), where $u^{\gamma}(k)$ is large, and a high-$k$ region ($k > k_{\mathrm{cut}}$), where $u^{\gamma}(k)$ is small. To construct $u^{\gamma}$ on a finite grid, we employ the Martyna-Tuckerman approach \cite{Martyna1999}:
\begin{equation}
    \begin{aligned}
    u^\gamma   &=\sum_{k_{\mathrm{low}}}|k_{\mathrm{low}}\rangle u^\gamma(k_{\mathrm{low}})\langle k_{\mathrm{low}}| \\   &\quad+\sum_{k_{\mathrm{high}}}\sqrt{u^\gamma(k_{\mathrm{high}})}\,|k_{\mathrm{high}}\rangle\langle k_{\mathrm{high}}|\,\sqrt{u^\gamma(k_{\mathrm{high}})} 
    \end{aligned}
\label{eq:exhange_kernel_split}
\end{equation}
Since $u^{\gamma}(k_{\mathrm{low}})$ is large, we evaluate it  deterministically using $N_{k_{\mathrm{low}}}$ $k$-points,  whereas $u^{\gamma}(k_{\mathrm{high}})$  are evaluated using  $N_{\alpha}$ sparse-stochastic vectors. 

The high $k$ contributions of the exchange kernel are approximated as

\begin{equation}
    \begin{aligned}
    &\sum_{k_{\mathrm{high}}}\sqrt{\left|u^\gamma(k_{\mathrm{high}})\right|}\,|k_{\mathrm{high}}\rangle\langle k_{\mathrm{high}}|\,\sqrt{\left|u^\gamma(k_{\mathrm{high}})\right|} \\
    &\qquad \approx \frac{1}{N_{\alpha}}\sum_{\alpha}|\xi_{\alpha}\rangle\langle \xi_{\alpha}|.
    \end{aligned}
\label{eq:exhange_kernel_high}
\end{equation}
The stochastic vectors $\left|\xi_{\alpha}\right\rangle$ are defined by

\begin{equation}
    \langle k_{\mathrm{high}} | \xi_{\alpha}\rangle= \sqrt{\left|u^\gamma(k_{\mathrm{high}})\right|}\,\alpha(k_{\mathrm{high}}),
\label{eq:exhange_kernel_high_sqrt}
\end{equation}
with support only in the corresponding high-$k$ subspaces. 

\begin{figure}[h]
    \centering
   \includegraphics[width=1\linewidth]{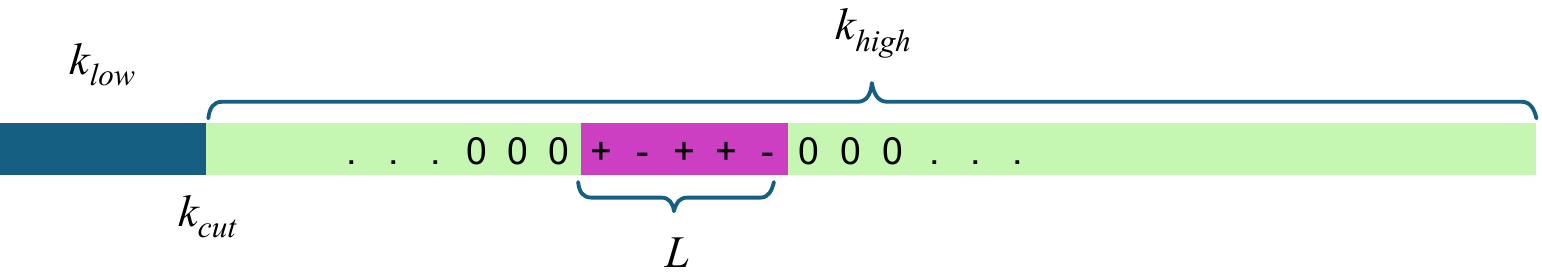}
    \caption{Schematic of the hybrid deterministic--stochastic sampling of the exchange kernel in $k$-space. The low-$k$ region, $k_{\mathrm{low}}$, below $k_{\mathrm{cut}}$ is treated deterministically, while the high-$k$ region, $k_{\mathrm{high}}$, is sampled using a sparse stochastic vector $\alpha$. The pink region represents the randomly positioned nonzero segment of length $L$, containing random $\pm 1$ values, while the remaining elements are zero.}
  \label{fig:k-region}
\end{figure}

The stochastic fragmented vectors, $\alpha(k_{\mathrm{high}})$, are

\begin{equation}
\alpha(k_{\mathrm{high}})=\pm \sqrt{\frac{N_{k_{\mathrm{high}}}}{L}}A_{\alpha}(k_{\mathrm{high}}),
\label{eq:short_vec}
\end{equation}
$A_{\alpha}(k)$ projects onto a randomly positioned fragment of length $L$:

\begin{equation}
    A_{\alpha}(k) =
    \begin{cases}
    1, & \text{if $k$ lies within fragment $\alpha$}, \\
    0, & \text{otherwise}.
    \end{cases}
\label{eq:fragment}
\end{equation}
Thus, each stochastic vector is nonzero only within a short reciprocal-space fragment and has randomly assigned signs within that fragment. The prefactor $\sqrt{N_{k_{\mathrm{high}}}/L}$ ensures that, with sufficient sampling, the fragmented vectors provide an unbiased representation of the high-$k$ subspace. Fig. \ref{fig:k-region} demonstrates how the $\alpha$ vectors samples the high-$k$ region.

The number of chosen stochastic vectors is chosen based on

\begin{equation}
    N_{\alpha}= \frac{\mathrm{cov.}\times N_{k_{\mathrm{high}}}}{L},
\end{equation}
where $\mathrm{cov.}$ is a coverage parameter that measures how often, on average, each point is sampled. As $\mathrm{cov.}$ becomes large, the $\alpha(k_{\mathrm{high}})$ forms an orthogonal basis

\begin{equation}
  \{
  \alpha (k_{\mathrm{high}})\alpha(k'_{\mathrm{high}})\}
=\delta_{k_{\mathrm{high}}k'_{\mathrm{high}}}.
\end{equation}
Our fragmented basis representation of the exchange operator is thus:

\begin{equation}
    u^{\gamma}= \sum_{\xi_{\alpha}} |\xi\rangle g_{\xi_{\alpha}} \langle \xi|
\end{equation}
where $g_{\xi}=\pm1$ tracks the sign of $u^{\gamma}$, and $\xi$ is treated deterministically below $k_{\mathrm{cut}}$ and sampled using $\alpha$ above $k_{\mathrm{cut}}$.:
\begin{equation}
    \langle k|\xi\rangle =
    \begin{cases}
    \sqrt{|u^{\gamma}(k_\mathrm{low})|},
    & k < k_{\mathrm{cut}}, \\[6pt]
    \langle k_{high}|\xi_\alpha\rangle=\langle k_{high}|\alpha\rangle,
    & k > k_{\mathrm{cut}}
    \end{cases}
\label{eq:split_k}
\end{equation}

We calculate the valence contribution of the exchange as follows:
\begin{equation}
\begin{aligned}
    \langle \overline{\phi}_q | X_{\mathrm{val}}^{\gamma} |
    \overline{\phi}_p \rangle
    &= - \sum_{st\xi_{\alpha}i}
    \langle \overline{\phi}_q \overline{\phi}_s | \xi \rangle
    g_{\xi}
    \langle \xi | \overline{\phi}_t \overline{\phi}_p \rangle
    C_{si} f_i C_{ti} \\
    &= - \sum_{i\xi}
    u^{*}_{\xi ,q,i}
    g_{\xi}
    u_{\xi,p,i}.
\end{aligned}
\end{equation}
where
\begin{equation}
    u_{\xi,q,i}
    \equiv \sqrt{f_i} \sum_s C_{si}
    \langle \xi | \overline{\phi}_s \overline{\phi}_q \rangle.
\end{equation}

Then, to account for the exchange contribution from the core states omitted from Eq.~\eqref{eq:X}, we perform a perturbative correction to the initial Kohn-Sham eigenvalues:

\begin{equation}
    \Delta_s= \langle \overline \psi_s| X^{\gamma}_\mathrm{core}| \overline \psi_s \rangle = -\sum_{f}^{N_\mathrm{core}} \langle \overline{\psi}_s \overline{\phi}_f|u^{\gamma}| \overline{\phi}_f \overline{\psi}_s \rangle
\label{core_corr}
\end{equation}
This term needs to be evaluated only once and can be added during the final iteration.

\section{Results}
We now demonstrate that OPAW-ngH achieves accuracy comparable to that of NCPP-ngH while using coarser grids. We first examine the convergence of both approaches with respect to the ngH parameters for two test systems, anthracene and $\mathrm{C}_{60}$. Finally, we compare the NCPP-ngH and OPAW-ngH results with reference calculations performed using ORCA 6.0 and NWChem \cite{Apr2020,Neese2011} with atom-centered localized orbital (AO) basis sets for hydrocarbon and flavylium polymethine dye systems. These comparisons demonstrate that NCPP-ngH and OPAW-ngH achieve agreement similar to the reference results.

All calculations use a simulation box that extends 6 Bohr beyond the molecule in each direction to prevent boundary-reflection effects.We use the grid averaged quantity $ds=(dV)^{1/3}$ to describe the grid resolution, as in previous studies \cite{Bazile2026,Nguyen2024}. For OPAW, LDA atomic datasets from the ABINIT database are used \cite{Jollet2014}, whereas the NCPP calculations use norm-conserving pseudopotentials in the Hamann form \cite{Hamann1979}. The exchange parameters $(\alpha,\beta,\gamma)$ are $(0.25,0.00,-)$ for PBE0, $(0.19,0.46,0.33 \mathrm{Bohr}^{-1})$ for CAM-LDA0, and $(0.00,1.00,\gamma_{\mathrm{opt}})$ for BNL, where $\gamma_{\mathrm{opt}}$ is optimally tuned for each molecular system.
\subsection{Convergence and Computational Efficiency}
\begin{figure}[h]
    \centering    \includegraphics[width=0.75\linewidth]{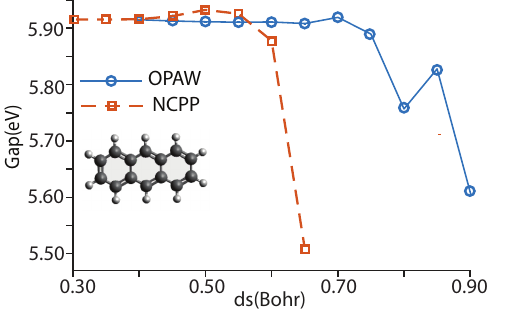}
    \caption{Comparison of ngH@CAM-LDA0 band gaps for anthracene calculated using NCPP and OPAW at $N_{k_{\mathrm{low}}}=5000$ and $N_{\alpha}=5000$ for varying grid spacings ($ds$).}
\label{fig:ant_conv}
\end{figure}

    Figure \ref{fig:ant_conv} shows the dependence of the anthracene ngH@CAM-LDA0 band gap on $ds$. As expected, OPAW-ngH maintains high accuracy at larger grid spacings than NCPP-ngH. The NCPP gap deviates significantly beyond $ds=0.6$ Bohr, whereas the OPAW gap remains stable up to $ds=0.75$ Bohr.

Next, we compare the stochastic uncertainty as a function of $N_{k_{\mathrm{low}}}$, $N_{\alpha}$, and $ds$ for OPAW and NCPP. As the number of real-space grid points decreases, we expect fewer deterministic components, $N_{k_{\mathrm{low}}}$, to be required to represent the low-$k$ region of the exchange kernel and fewer stochastic vectors, $N_{\alpha}$, to be required to sample its high-$k$ components.

Table \ref{tab:ncpp_opaw_errs} confirms this expectation. We examine the dependence of the standard deviation of the anthracene band gap on $N_{\alpha}$ and $N_{k_{\mathrm{low}}}$ using ngH@CAM-LDA0. The standard deviation is calculated from 25 independent stochastic configurations of the calculated gap. In particular, OPAW achieves a lower standard deviation at a coarser grid spacing than NCPP does at a finer grid spacing, despite using smaller values of $N_{\alpha}$ and $N_{k_{\mathrm{low}}}$.

\begin{table}[htbp]
    \centering
    \small
    \begin{tabular}{|rr|rr|rr|}
        \hline
        \multicolumn{2}{|c|}{}
        & \multicolumn{2}{c|}{NCPP}
        & \multicolumn{2}{c|}{OPAW} \\
        \hline
        $N_{k_\mathrm{low}}$ & $N_{\alpha}$
        & Gap (eV) & Std. Dev (eV) & Gap (eV) & Std. Dev. (eV) \\
        \hline
        2500 & 5000 & 5.92 & 0.02 & 5.92 & 0.01 \\
         625 & 5000 & 5.91 & 0.05 & 5.92 & 0.02 \\
        2500 &  625 & 5.92 & 0.03 & 5.92 & 0.02 \\
         625 &  625 & 5.92 & 0.06 & 5.92 & 0.04 \\
        \hline
    \end{tabular}
    \caption{ngH@CAM-LDA0 band gaps and Std.Dev.(Standard deviation) for NCPP at $ds = 0.4$ Bohr and OPAW at $ds = 0.7$ Bohr for anthracene.}
    \label{tab:ncpp_opaw_errs}
\end{table}

\begin{figure}[h]
    \centering
    \includegraphics[width=0.90\linewidth]{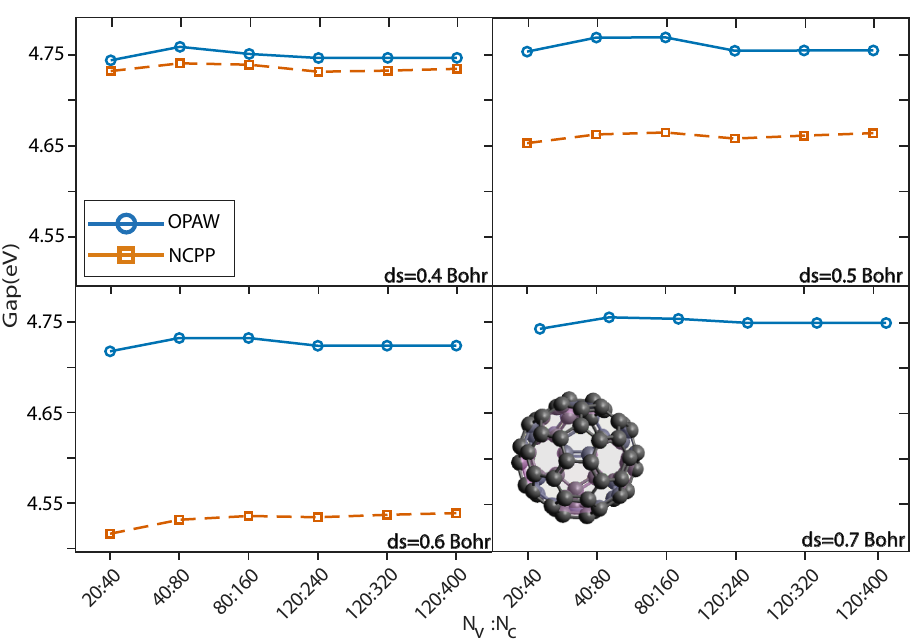}
    \caption{Comparison of the $\mathrm{C}_{60}$ ngH@CAM-LDA0 band gap obtained with NCPP and OPAW for different $N_v:N_c$ pairs and grid spacings ($ds$). For $N_v < 120$, the core correction is evaluated using Eq.~\eqref{core_corr}. $N_{k_{\mathrm{low}}}$ is set to $5{,}000$, and the number of SCF cycles is fixed at five.}
    \label{fig:Nv:Nc}
\end{figure}

Next, we examine the convergence of another set of ngH parameters, $N_v$ and $N_c$, for both OPAW and NCPP at different grid spacings. Figure \ref{fig:Nv:Nc} shows the calculated gap as a function of the active basis-set size, $N_v+N_c$, for several grid spacings. There is no significant difference in the convergence behavior of OPAW and NCPP as $N_v$ and $N_c$ are increased; both methods follow the same convergence trend. Moreover, for OPAW, the calculated gap remains nearly unchanged at substantially coarser grid spacings, demonstrating that convergence with respect to $N_v$ and $N_c$ is largely insensitive to grid spacing.

\begin{figure}[H]
    \centering
    \includegraphics[width=0.75\linewidth]{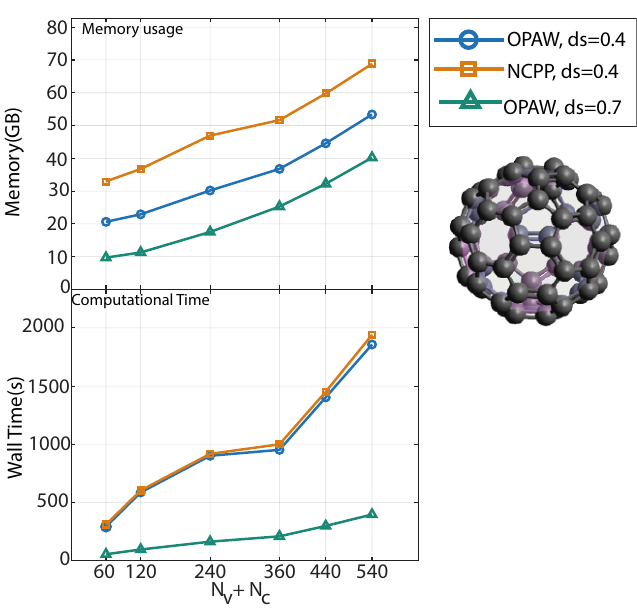}
    \caption{Comparison of ngH@CAM-LDA0 computational time per core and total memory usage for $\mathrm{C}_{60}$ using OPAW at grid spacings $ds = 0.4$ Bohr and $0.7$ Bohr and NCPP at $ds = 0.4$ Bohr, as a function of $N_v + N_c$. All calculations use 60 cores. Computational time is reported per core in seconds, while memory usage is reported in GB for all 60 cores combined.}
    \label{fig:computional_time}
\end{figure}

Finally, $\mathrm{C}_{60}$ is used to compare the computational cost and memory requirements of OPAW and NCPP with ngH@CAM-LDA0. As shown in Fig. \ref{fig:computional_time}, at $ds=0.4$ Bohr, OPAW has slightly higher computational and memory costs than NCPP. This additional overhead arises from the preparation and evaluation of PAW-specific quantities and operations, such as $\hat{D}^{\gamma}$ and the application of the $S^{-1/2}$ operator in the OPAW Hamiltonian, Eq. \ref{eq:opaw_ham}. Despite this slight overhead, OPAW maintains high accuracy at a coarser grid spacing ($ds=0.7$ Bohr), as demonstrated in Fig. \ref{fig:Nv:Nc}, while substantially reducing both computational time and memory usage, as shown in Fig. \ref{fig:computional_time}.

\subsection{Benchmarking}
\begin{figure}[H]
    \centering  \includegraphics[width=0.5\linewidth]{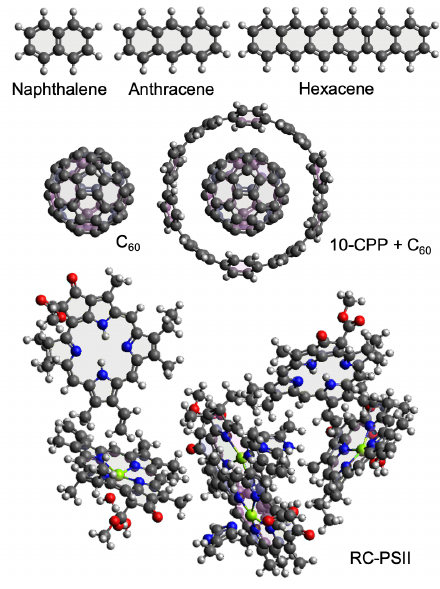}
    \caption{Optimized molecular structure of hydrocarbon and RC-PSII systems used in this work.}
  \label{fig:hydrocarbon}
\end{figure}

In this section, we benchmark OPAW-ngH and NCPP-ngH against all-electron calculations performed using AO basis sets with ORCA and NWChem. The molecules studied include naphthalene, anthracene, hexacene, $\mathrm{C}_{60}$, and $\mathrm{C}_{60}+\text{10CPP}$. All hydrocarbon systems were optimized in vacuum at the B3LYP+D4/def2-TZVPPD level and are shown in Fig. \ref{fig:hydrocarbon}. To further demonstrate the applicability of OPAW-ngH to large-scale calculations, we applied it to the Photosystem II reaction center (RC-PSII), shown in Fig. \ref{fig:hydrocarbon}. The atomic coordinates for RC-PSII were taken from Ref. \cite{Frster2022}, where the structure was optimized at the PBE/def2-TZVP-MM level.
\begin{table}[H]
    \centering
    \small
    \begin{tabular}{|l|c|c|c|c|c|c|c|}
        \hline
        & \multicolumn{6}{c|}{ngH}
        & ORCA \\
        \hline
        Molecule
        & $N_{\mathrm{occ}}$
        & NCPP $ds$
        & OPAW $ds$
        & $N_{k_\mathrm{low}}$
        & $\mathrm{cov.}$
        & $N_v:N_c$
        & AO Basis Functions \\[-2pt]
        &
        &
        (Bohr)
        & (Bohr)
        &
        &
        &
        & \\
        \hline
        Naphthalene
        & 24 & 0.35 & 0.7 & 12631 & 5 & $24:48$ & 362 \\
        \hline
        Anthracene
        & 33 & 0.30 & 0.7 & 5019 & 5 & $33:66$ & 496 \\
        \hline
        Hexacene
        & 60 & 0.5 & 0.7 & 5305 & 5 & $60:120$ & 898 \\
        \hline
        $\mathrm{C}_{60}$
        & 120 & 0.4 & 0.7 & 4945 & 5 & $120:240$ & 1740 \\
        \hline
        $10\text{-CPP}+\mathrm{C}_{60}$
        & 260 & 0.5 & 0.8 & 4011 & 5 & $200:400$ & 3000 \\
        \hline
        RC-PSII
        & 660 & 0.5 & 0.6 & 3953 & 5 & $200:400$ & - \\
        \hline
    \end{tabular}
    \caption{ngH calculation parameters and corresponding numbers of ORCA AO basis functions (aug-cc-pVDZ) for the molecular systems studied. A core correction is applied when $N_v < N_{\mathrm{occ}}$ in the ngH formalism.}    \label{tab:molecular-parameters}
\end{table}
For small to medium molecular systems with $N_\mathrm{occ} \leq 200$, $N_v$ is set to $N_\mathrm{occ}$ and $N_c=2N_\mathrm{occ}$. For larger systems with $N_\mathrm{occ}>200$, $N_v=200$ and $N_c=400$. The $ds$ values range from approximately $0.30$ to $0.50$ Bohr for NCPP and from $0.60$ to $0.80$ Bohr for OPAW. All ORCA 6.0 calculations use the aug-cc-pVDZ basis set, and the number of basis functions for each system is listed in Table \ref{tab:molecular-parameters}.

\begin{table}[H]
    \centering
    \small
    \begin{tabular}{|l|c|c|c|}
        \hline
        Molecule
        & NCPP-ngH Gap
        & OPAW-ngH Gap
        & ORCA Gap \\[-2pt]
        &
        (eV)
        & (eV)
        & (eV) \\
        \hline
        Naphthalene
        & 7.16 & 7.13 & 7.13 \\
        \hline
        Anthracene
        & 5.92 & 5.92 & 5.87 \\
        \hline
        Hexacene
        & 3.71 & 3.72 & 3.67 \\
        \hline
        $\mathrm{C}_{60}$
        & 4.75 & 4.73 & 4.77 \\
        \hline
        $10\text{-CPP}+\mathrm{C}_{60}$
        & 4.17 & 4.16 & 4.11 \\
        \hline
        RC-PSII
        & 3.66 & 3.67 & - \\
        \hline
    \end{tabular}
    \caption{Band gaps calculated using NCPP-ngH, OPAW-ngH, and ORCA with an AO basis for various molecular systems using the CAM-LDA0 functional.}
    \label{tab:cam_lda_0}
\end{table}

\begin{table}[H]
    \centering
    \small
    \begin{tabular}{|l|c|c|c|c|}
        \hline
        Molecule
        & Optimal $\gamma$
        & NCPP-ngH Gap
        & OPAW-ngH Gap
        & NWChem Gap \\[-2pt]
        & (Bohr$^{-1}$)
        & (eV)
        & (eV)
        & (eV) \\
        \hline
        Naphthalene
        & 0.285 & 8.59 & 8.58 & 8.54 \\
        \hline
        $\mathrm{C}_{60}$
        & 0.189 & 5.41 & 5.42 & 5.40 \\
        \hline
        RC-PSII
        & 0.120 & 3.81 & 3.79 & - \\
        \hline
    \end{tabular}
  \caption{Optimal-$\gamma$ BNL band gaps calculated using NCPP-ngH, OPAW-ngH, and NWChem with the aug-cc-pVDZ AO basis set.}
\label{tab:BNL_gaps}
\end{table}

\begin{table}[H]
    \centering
    \small
    \begin{tabular}{|l|c|c|c|}
        \hline
        Molecule
        & NCPP-ngH Gap
        & OPAW-ngH Gap
        & AO Gap \\[-2pt]
        & (eV)
        & (eV)
        & (eV) \\
        \hline
        Naphthalene
        & 5.02 & 4.97 & 5.04 \\
        \hline
        $\mathrm{C}_{60}$
        & 2.92 & 2.91 & 2.97 \\
        \hline
        Hexacene
        & 2.01 & 1.97 & 1.99 \\
        \hline
    \end{tabular}
    \caption{PBE0 band gaps calculated using NCPP-ngH, OPAW-ngH, and ORCA 6.0 with the aug-cc-pVDZ AO basis set.}
     \label{tab:pbe0}
\end{table}

The CAM-LDA0 functional is used for all hydrocarbon molecular systems and benchmarked against ORCA calculations using the aug-cc-pVDZ basis set. In addition, BNL results are taken from previous work \cite{Bradbury2023}, in which the aug-cc-pVDZ basis set was used for naphthalene and $\mathrm{C}_{60}$ with NWChem. Finally, PBE0 calculations are performed for naphthalene, $\mathrm{C}_{60}$, and hexacene and benchmarked against ORCA calculations. The CAM-LDA0, BNL, and PBE0 gaps are shown in Tables \ref{tab:cam_lda_0}, \ref{tab:BNL_gaps}, and \ref{tab:pbe0}, respectively. The results show that OPAW-ngH agrees well with NCPP-ngH, with differences in the calculated gaps ranging from 0.01 to 0.05 eV. Both NCPP-ngH and OPAW-ngH also show reasonable agreement with the AO calculations.

\begin{figure}[H]
    \centering
    \includegraphics[width=0.5\linewidth]{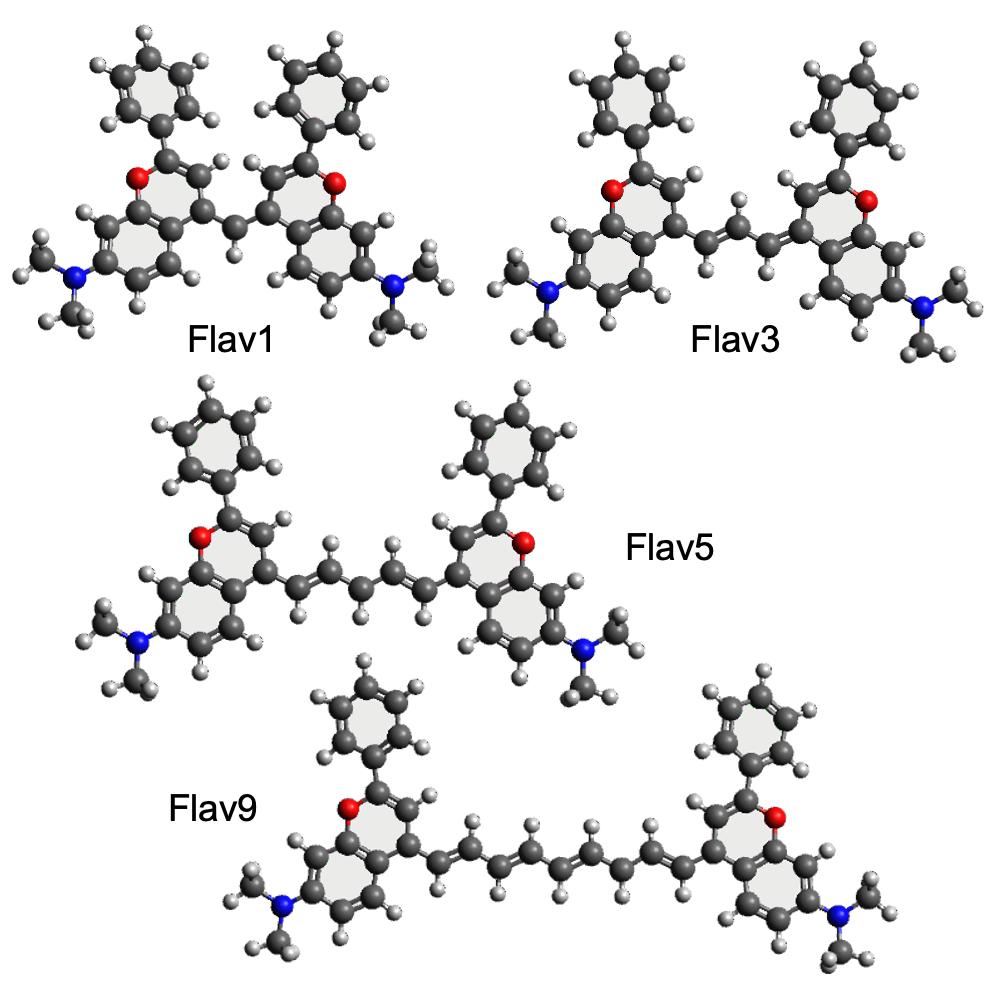}
    \caption{Optimized molecular structures of the flavylium polymethine dyes (Flav) studied in this work.}
  \label{fig:flavylium_image}
\end{figure}

Finally, we perform benchmark calculations for several flavylium polymethine dye (Flav) systems. These systems include the closed-shell, positively charged ($+1$) Flav1, Flav3, Flav5, and Flav9 molecules (Fig. \ref{fig:flavylium_image}). Their geometries are optimized in implicit water at the B3LYP+D4/def2-TZVPPD level. Polymethine dyes have highly delocalized frontier orbitals and therefore require fine grid spacings for plane-wave NCPP calculations \cite{Li2025}. This feature makes them well suited for demonstrating the advantage of OPAW, which remains accurate at larger grid spacings.

\begin{table}[H]
    \centering
    \small
    \begin{tabular}{|l|c|c|c|c|c|c|c|c|}
        \hline
        & \multicolumn{7}{c|}{ngH}
        & ORCA \\
        \hline
        Molecule
        & $N_{\mathrm{occ}}$
        & OPAW $ds$
        & NCPP $ds$
        & $N_{k_\mathrm{low}}$
        & $N_{\alpha}$
        & $\mathrm{cov.}$
        & $N_v:N_c$
        & AO Basis Functions \\[-2pt]
        &
        &
        (Bohr)
        & (Bohr)
        &
        &
        &
        &
        & \\
        \hline
        Flav1
        & 96 & 0.60 & 0.40 & 867 & 1000 & 10 & $96:400$ & 1410 \\
        \hline
        Flav3
        & 101 & 0.70 & 0.40 & 953 & 1000 & 10 & $101:400$ & 1486 \\
        \hline
        Flav5
        & 106 & 0.70 & 0.40 & 1195 & 1000 & 10 & $106:400$ & 1562 \\
        \hline
        Flav9
        & 112 & 0.85 & 0.40 & 3743 & 1000 & 10 & $112:400$ & 1714 \\
        \hline
    \end{tabular}
     \caption{ngH calculation parameters and corresponding numbers of AO basis functions (aug-cc-pVDZ) in ORCA 6.0 for the flavylium polymethine dyes (Flavs).}    \label{tab:flav_parameters}
\end{table}

We use the CAM-LDA0 functional to benchmark these systems. Table \ref{tab:flav_parameters} shows that OPAW permits grid spacings at least 1.5 times larger than those used for NCPP. As shown in Table \ref{tab:flav_gaps}, the band gaps obtained with OPAW-ngH and NCPP-ngH differ by $0.01$-$0.08$ eV, while their deviations from the ORCA reference values range from $0.06$ to $0.15$ eV and from $0.05$ to $0.10$ eV, respectively. These discrepancies may arise from differences in the numerical representations (real-space grids versus AO basis sets) or from the finite number of conduction states ($N_c=400$); Table \ref{tab:flav_parameters}.

\begin{table}[H]
    \centering
    \small
    \begin{tabular}{|l|c|c|c|}
        \hline
        Molecule
        & OPAW-ngH Gap
        & NCPP-ngH Gap
        & ORCA AO Gap \\[-2pt]
        &
        (eV)
        & (eV)
        & (eV) \\
        \hline
        Flav1
        & 4.37 & 4.39 & 4.49 \\
        \hline
        Flav3
        & 3.94 & 4.02 & 4.09 \\
        \hline
        Flav5
        & 3.63 & 3.64 & 3.71 \\
        \hline
        Flav9
        & 3.15 & 3.16 & 3.21 \\
        \hline
    \end{tabular}
 \caption{Band gaps calculated using NCPP-ngH, OPAW-ngH, and ORCA with the aug-cc-pVDZ AO basis set for the Flavs using the CAM-LDA0 functional.}
    \label{tab:flav_gaps}
\end{table}
\section{Conclusion}
We implemented OPAW within the ngH formalism and benchmarked its accuracy and efficiency against NCPP-ngH. OPAW-ngH reproduces NCPP-ngH band gaps on substantially coarser grids while exhibiting similar convergence behavior. Although OPAW introduces a slight computational overhead, the $\mathrm{C}_{60}$ benchmarks demonstrate that retaining accuracy on coarser grids reduces both computational time and memory usage. Comparisons with AO-basis ORCA and NWChem calculations for hydrocarbons and flavylium polymethine dyes provide an additional benchmark, showing that OPAW-ngH and NCPP-ngH yield similar band gaps.

One promising future direction is to extend this approach to large biological systems by combining the coarse-grid efficiency of OPAW with super-resolution techniques for reconstructing optical spectra. Super-resolution methods \cite{Mallat1993,Schmidt1986} recover real-time TDDFT spectra using fewer time points and shorter propagation times while retaining high resolution in the frequency domain. One particularly attractive approach is the broad-yet-narrow-description (BYND) method \cite{Kick2024}. By extending OPAW-ngH to hybrid real-time TDDFT, as done in our previous NCPP implementation \cite{Sereda2024}, and combining it with BYND, we anticipate a substantial reduction in the computational cost of generating high-resolution optical spectra for these systems, enabling simulations that would otherwise be prohibitively expensive.

Another promising direction is to extend OPAW to the stochastic Bethe-Salpeter equation (sBSE), following our previous NCPP-sBSE implementations \cite{Bradbury2023,Bradbury2022_3}. The efficient evaluation of matrix elements of the screened Coulomb interaction, $W$, within OPAW-sGW \cite{Bazile2026} can be used to construct the statically screened Coulomb matrix required for sBSE calculations using the same stochastic TDH approach employed in OPAW-sGW. Our previous studies have demonstrated that hybrid-DFT eigenstates provide an excellent starting point for BSE calculations: optimally tuned hybrid fundamental gaps receive only small $GW$ corrections in our sGW study \cite{Allen2024}, while sBSE-derived optical spectra obtained using a hybrid-DFT starting point without quasiparticle energy corrections show close agreement with experiment for polymethine cyanine dyes \cite{Bradbury2024}. OPAW GKS eigenvalues and eigenstates can therefore provide a hybrid-DFT starting point for sBSE calculations without explicitly calculating $GW$ quasiparticle energies. This approach could enable accurate optical spectra at reduced computational cost. Furthermore, the PAW reconstruction of the wavefunctions near the nuclei provides a promising route toward extending the sBSE framework to core-level excitations and to chemically complex systems, including transition-metal complexes \cite{Vinson2010,Varrassi2021}.

\section{Acknowledgments}
We acknowledge the computational resources provided by the Expanse cluster at the San Diego Supercomputer Center (SDSC) through allocation PHY240131  under the Advanced Cyberinfrastructure Coordination Ecosystem: Services \& Support (ACCESS) program. This work was supported by the National Science Foundation (NSF) and the United States-Israel Binational Science Foundation (BSF) under Grant Nos. CHE-2245253 and BSF-2024265,
respectively. BYL is also grateful for support from the Azrieli Foundation through the Azrieli International Postdoctoral Fellowship.

\bibliography{ref.bib}

\end{document}